\documentclass[aps,prd,twoside,twocolumn,superscriptaddress,floatfix]{revtex4-2}
\usepackage{amsmath}
\usepackage{amssymb}
\usepackage{array}[=2016-10-06]
\usepackage{bm}
\usepackage{booktabs}
\usepackage{graphicx}
\usepackage{tabularx}
\usepackage[colorlinks=true]{hyperref}

\newcommand{\zre}{z_{\ast}}
\newcommand{\Dz}{\Delta z_{\ast}}
\newcommand{\ares}{A_{\rm res}}
\newcommand{\nfg}{n_{\rm fg}}
\newcommand{\hi}{{\rm HI}}
\newcommand{\hifast}{{\texttt{21cmFAST}}}
\newcommand{\camb}{\texttt{CAMB}}

\begin{document}
\title{Joint constraints on the epoch of reionization from the cosmic microwave background and 21-cm global signal}

\author{Shuo Zhang}
\affiliation{Department of Astronomy, University of Science and Technology of China, Hefei 230026, China}
\affiliation{School of Astronomy and Space Science, University of Science and Technology of China, Hefei 230026, China}

\author{Chang Feng}
\email[Corresponding author: ]{changfeng@ustc.edu.cn}
\affiliation{Department of Astronomy, University of Science and Technology of China, Hefei 230026, China}
\affiliation{School of Astronomy and Space Science, University of Science and Technology of China, Hefei 230026, China}

\author{Filipe B. Abdalla}
\affiliation{Department of Astronomy, University of Science and Technology of China, Hefei 230026, China}
\affiliation{School of Astronomy and Space Science, University of Science and Technology of China, Hefei 230026, China}

\author{Luis Hector Gonzalez Villegas}
\affiliation{Department of Astronomy, University of Science and Technology of China, Hefei 230026, China}
\affiliation{School of Astronomy and Space Science, University of Science and Technology of China, Hefei 230026, China}

\begin{abstract}
The epoch of reionization (EoR) is a unique cosmological stage but remains largely unexplored due to the extremely faint signatures that are hard to measure at radio and optical wavelengths. The EoR bridges the gap between the early and late universe and can provide crucial information for understanding fundamental questions including formation of the first luminous objects. In this work, we simulate the evolution of neutral hydrogen brightness temperature and ionization process with astrophysical effects incorporated, and investigate the impact of different ionization history on both the 21-cm global signal and the cosmic microwave background (CMB) anisotropies. We adopt the Bayesian formalism and run Markov chain Monte Carlo analysis to constrain the EoR timing and duration using the 21-cm global signal as a probe of the ionization history in conjunction with the CMB observations.
We find that the joint dataset combining the future high sensitivity CMB and global signal can place tight constraints on the ionization history under idealized conditions. Also, we investigate the impact of foreground residuals, systematic and astrophysical effects on the inference of the EoR ionization history.
The work demonstrates that the 21-cm global signal is a promising probe of ionization history and can offer insights into the tensions among cosmological parameters.

\end{abstract}

\maketitle

\section{Introduction}
\label{sec:intro}

The epoch of reionization (EoR) is a unique stage of cosmological evolution during which the universe transitioned from fully neutral to fully ionized~\cite{eorcmb1,eorhi}. The transparency of the universe can be quantified by the optical depth $\tau$, which is a key measurement of the EoR and is one of the six cosmological parameters in the $\Lambda$ cold dark matter ($\Lambda$CDM) model~\cite{Planck2020_CosmologicalParameters}.

Free electrons at the EoR can generate a large-scale electriclike polarization pattern ($E$-mode) on the cosmic microwave background (CMB) due to Thomson scattering, and the amplitude of the reionization signal depends on the optical depth, which can be determined by the large-scale CMB observations. The optical depth was first measured to be $\tau=0.087\pm0.017$ from the datasets of Wilkinson Microwave Anisotropy Probe (WMAP)~\cite{wmaptau}. However, a much smaller value of $\tau=0.054\pm 0.007$ was measured by Planck at a higher sensitivity~\cite{Planck2020_CosmologicalParameters}.

The optical depth measures the integrated electron density along the line of sight and has profound implications for cosmological problems. Given the degeneracy between the optical depth and the sum of neutrino masses, decreasing the optical depth can result in a negative neutrino mass as found in the recent analysis of Dark Energy Spectroscopic Instrument (DESI)~\cite{negativenu}. On the contrary, the sum of neutrino masses can become positive again if the optical depth is large enough as validated in Refs.~\cite{taunu2,taunu1} and recent work showed that it is also possible to obtain a larger $\tau$ if the impact of cosmic birefringence on the polarization is taken into account~\cite{toshiya}.
However, it is hard to just rely on the large-scale reionization signal to infer the EoR physics because it is highly contaminated by Galactic foregrounds and has a small number of modes~\cite{Planck2020_CMBLikelihood}.

Moreover, the optical depth may be anisotropic given the complex morphology of the ionized bubbles~\cite{bmodereion}. Spatially distributed ionized bubbles at the EoR can create patchy screening effects on the CMB polarization, thereby generating a contaminating $B$-mode signal on that of primordial gravitational waves~\cite{anireion}.
Also, the free electrons of the galaxy clusters can kick off the ambient CMB photons and generate a faint kinetic Sunyaev--Zel'dovich (SZ) signal~\cite{kszreion}, which has been measured by Atacama Cosmology Telescope and South Pole Telescope using the small-scale temperature data~\cite{actksz,sptksz}, but can only set weak constraints on the EoR timing.

The CMB has rich information for the EoR; however, the optical depth is degenerate with other parameters since it is an integrated quantity. Thus, the CMB may not ultimately break all the degeneracies due to the cosmic-variance limitation. On the other hand, the CMB is mainly affected by the free electrons at the EoR while other signatures arising from the neutral hydrogen can be complementary EoR probes.

The global 21-cm signal, which is a sky-averaged brightness temperature $T_{21}$ of neutral hydrogen (HI), is believed to have a unique absorption trough around $z\sim17$ and an emission bump around the EoR~\cite{Furlanetto2006_21cmReview,PritchardLoeb2012_21cmReview}. The monopole absorption trough has attracted a lot of attention recently due to the strong absorption trough detected by the Experiment to Detect the Global EoR Signature (EDGES)~\cite{Bowman2018_EDGES}, although its origin is still under debate~\cite{Hills2018_EDGESConcerns,SimsPober2020_EDGESSystematics,Singh2022_SARAS3}.
Future radio experiments will have enormous sensitivities and may precisely detect the global signal~\cite{deLeraAcedo2022_REACH}.

The emission bump during the EoR is formed when the spin temperature of the neutral hydrogen became higher than the CMB radiation temperature, and is approximately proportional to the neutral fraction, i.e., $T_{21}\sim x_{\rm HI}(z)$ at the end of the ionization history. This simple relation provides a clean approach to constraining the low-redshift part of \(\tau\) with little model dependence~\cite{Liu2016_TauNuisance}. As found in Ref.~\cite{Fialkov2016_TauFromGlobal}, the global signal alone could recover \(\tau\) to sub-percent precision in most heating scenarios if the foregrounds are carefully mitigated. And a combination with the CMB and quasar absorption data can achieve an even tighter constraint on \(\tau\)~\cite{Chatterjee2021_CosmoReionMC}.

In this work, we investigate the EoR inference with both the CMB and the global signal. Our analysis is novel in a few aspects. 1) We replace the hyperbolic tangent function of ionization fraction adopted in the standard CMB calculations by a more realistic ionization history computed by \hifast~\cite{Mesinger2011_21cmFAST}. 2) We validate the Bayesian EoR inference with the CMB mock data and global signal while taking into account the realistic effects such as the foreground residuals and systematic effects. The paper is organized as follows. We describe the global spectrum models with the EoR signatures in Sec.~\ref{sec:gs} and describe the CMB mock data with the EoR physics in Sec.~\ref{sec:cmb}. We describe the Bayesian analysis in Sec.~\ref{sec:inference}. We then present and discuss the results in Sec.~\ref{sec:results} and conclude in Sec.~\ref{sec:conclusions}.

\section{Reionization signatures on neutral hydrogen brightness temperature}
\label{sec:gs}

We model the 21-cm global signal and the CMB power spectra with the same reionization history. We calculate the global signal and the ionization history $x_e(z)$ with \hifast~\cite{Mesinger2011_21cmFAST,Murray2020_21cmFASTv3}, and incorporate the simulated ionization history into the CMB Boltzmann code \camb~\cite{Lewis2000_CAMB}.

The global 21-cm signal is the sky-averaged differential brightness temperature and can be expressed as
\begin{equation}
\begin{aligned}
T_{21}(z)\equiv\overline{\delta T_b}(z) &\simeq
27~{\rm mK}\,
x_{\rm HI}(z)
\left[1-\frac{T_\gamma(z)}{T_s(z)}\right] \\
&\quad\times
\left(\frac{\Omega_b h^2}{0.023}\right)
\left[\frac{0.15}{\Omega_m h^2}\frac{1+z}{10}\right]^{1/2},
\end{aligned}
\label{eq:t21_basic}
\end{equation}
where \(x_{\rm HI}\) is the volume-averaged neutral fraction, \(T_\gamma\) is the CMB temperature, and \(T_s\) is the spin temperature~\cite{Furlanetto2006_21cmReview,PritchardLoeb2012_21cmReview}. Also, the cosmological parameters, such as the energy density fractions of baryons ($\Omega_b$) and matter ($\Omega_m$) and Hubble constant $h$, are also involved in the 21-cm global signal.

The global signal contains two characteristic absorption troughs at $z\sim 80$ and $z\sim 17$. The first absorption trough is created at the dark ages when collisions of neutral hydrogen atoms became less frequent as the universe expanded and the spin temperature started to track the CMB radiation temperature instead of the baryon temperature. The second absorption trough is formed when the Lyman-$\alpha$ photons of the first objects forced the spin temperature to track the baryon temperature. With the X-ray heating from the first galaxies, both the spin and baryon temperatures became much higher than the radiation temperature, i.e., $T_{\gamma}/T_s\sim0$; thus, the brightness temperature of neutral hydrogen is linearly proportional to the neutral fraction $x_{\rm HI}(z)$ in Eq.~(\ref{eq:t21_basic}) at low redshift.

\begin{figure}[tbp]
\centering
\includegraphics[width=\columnwidth]{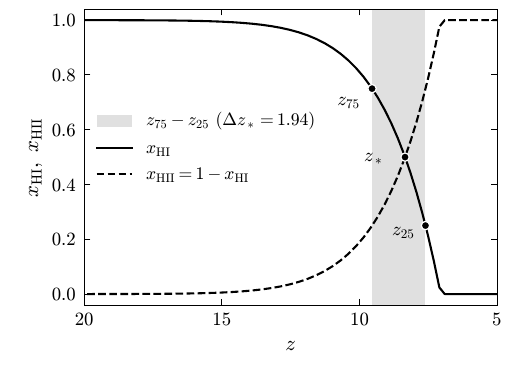}
\caption{A representative ionization history calculated by \hifast. The time evolution of the neutral fraction \(x_{\rm HI}\) and the ionized fraction \(x_{\rm HII}=1-x_{\rm HI}\) is shown in solid and dashed lines, respectively. The shaded band denotes the EoR with a timing at \(\zre\) and a duration of \(\Dz=1.94\).}
\label{fig:fiducial_history}
\end{figure}

To quantify the EoR inference, we define an EoR timing with a midpoint redshift \(\zre\) at \(x_{\rm HI}(\zre)=0.5\), and the EoR duration \(\Dz\equiv z_{75}-z_{25}\) corresponding to \(x_{\rm HI}(z_{75})=0.75\) and
\(x_{\rm HI}(z_{25})=0.25\) in Fig.~\ref{fig:fiducial_history}.

The 21-cm global signal is affected by a few astrophysical parameters~\cite{Park2019_21cmFASTGalaxyParameters}. In this work, we mainly focus on four astrophysical parameters involved in the following equations
\begin{equation}
\begin{aligned}
f_\star(M_h)&\propto f_{\star,10}\left(\frac{M_h}{10^{10}M_\odot}\right)^{\alpha_\star}, \\
f_{\rm esc}(M_h)&\propto f_{{\rm esc},10}\left(\frac{M_h}{10^{10}M_\odot}\right)^{\alpha_{\rm esc}}
\end{aligned}
\label{eq:astro_mass_scalings}
\end{equation}
to account for star formation efficiencies in halos of mass \(M_h\) with \((f_{\star,10},\alpha_\star)\) and numbers of ionizing photons escaping into the intergalactic medium (IGM) with \((f_{{\rm esc},10},\alpha_{\rm esc})\).
Also, we consider a turnover mass \(M_{\rm turn}\) below which the star formation is suppressed, and a star-formation timescale \(t_\star\).
To model the X-ray emission, we consider the X-ray luminosity per unit star-formation rate \(L_X/{\rm SFR}\) in units of \({\rm erg\,s^{-1}\,M_\odot^{-1}\,yr}\) and a low-energy cutoff \(E_0\). We follow the \hifast\ convention and uniformly sample the parameters \(f_{\star,10}\), \(f_{{\rm esc},10}\), \(M_{\rm turn}\), and \(L_X/{\rm SFR}\) in logarithmic space. We list the fiducial values and priors in Table~\ref{tab:astro_params}.

\begin{table*}[t]
\centering
\caption{Fiducial values and priors of astrophysical parameters introduced in \hifast~\cite{Park2019_21cmFASTGalaxyParameters}.}
\label{tab:astro_params}
\small
\begin{tabularx}{\textwidth}{@{}lccX@{}}
\toprule
Parameters & Fiducial values & Priors & Definition \\
\midrule
\(\log_{10} f_{\star,10}\) & \(-1.3\) & \([-3,\,0]\) & star-formation efficiency normalization at \(10^{10}M_\odot\) \\
\(\log_{10} f_{{\rm esc},10}\) & \(-1.0\) & \([-3,\,0]\) & ionizing escape-fraction normalization at \(10^{10}M_\odot\) \\
\(\log_{10}(M_{\rm turn}/M_\odot)\) & \(8.7\) & \([8,\,10]\) & low-mass turnover scale for star formation \\
\(\log_{10}[L_X/{\rm SFR}]\) & \(40.5\) & \([38,\,42]\) & X-ray luminosity per unit star-formation rate, with \(L_X/{\rm SFR}\) in \({\rm erg\,s^{-1}\,M_\odot^{-1}\,yr}\) \\
\(\alpha_\star\) & \(0.5\) & \([-0.5,\,1]\) & stellar-efficiency mass slope \\
\(\alpha_{\rm esc}\) & \(-0.5\) & \([-1,\,0.5]\) & escape-fraction mass slope \\
\(t_\star\) & \(0.5\) & \([0.01,\,1]\) & star-formation timescale as a fraction of the Hubble time \\
\(E_0\) [eV] & \(500\) & \([200,\,1500]\) & low-energy cutoff for escaping X-rays \\
\bottomrule
\end{tabularx}
\end{table*}

\begin{figure}[tbp]
\centering
\includegraphics[width=\columnwidth]{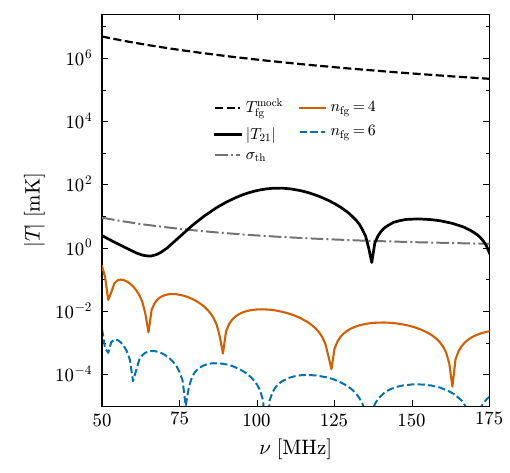}
\caption{Components of the raw global 21-cm signal within \(50\text{--}175~{\rm MHz}\). We show the mock radio foreground \(T_{\rm fg}^{\rm mock}\) as a dashed black line, the absolute fiducial 21-cm global signal \(|T_{21}|\) as a solid black line, the instrumental thermal noise \(\sigma_{\rm th}\) as a dash-dotted gray line, and the foreground-fit residuals with a polynomial order \(\nfg=4\) as a solid orange line and \(\nfg=6\) as a dashed blue line.}
\label{fig:foreground_residuals}
\end{figure}

\begin{figure*}[t]
\begin{minipage}[t]{0.48\textwidth}
\centering
\includegraphics[width=\linewidth]{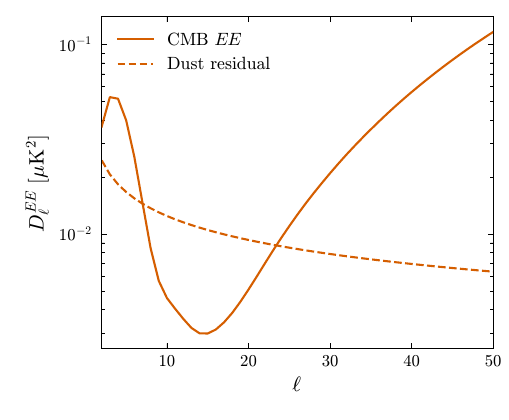}
(a) Low-\(\ell\) \(EE\) mock data.
\end{minipage}\hfill
\begin{minipage}[t]{0.48\textwidth}
\centering
\includegraphics[width=\linewidth]{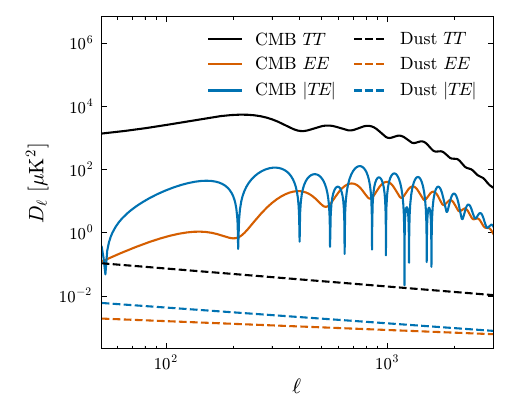}
(b) High-\(\ell\) mock data.
\end{minipage}
\caption{Components of mock CMB data at different angular scales. We show the CMB \(TT\), \(TE\), and \(EE\) power spectra and foreground residuals in solid and dashed lines, respectively. To model the foreground residuals, we use the model defined in Eq.~(\ref{eq:cmb_tt_dust_angular_template})~\cite{Planck2020_CMBLikelihood,Planck2020_PolarizedDust}. Here, $D_{\ell}=\ell(\ell+1)C_\ell/(2\pi)$.}
\label{fig:cmb_mock}
\end{figure*}

\begin{figure*}[tbp]
\centering
\includegraphics[width=5.2in]{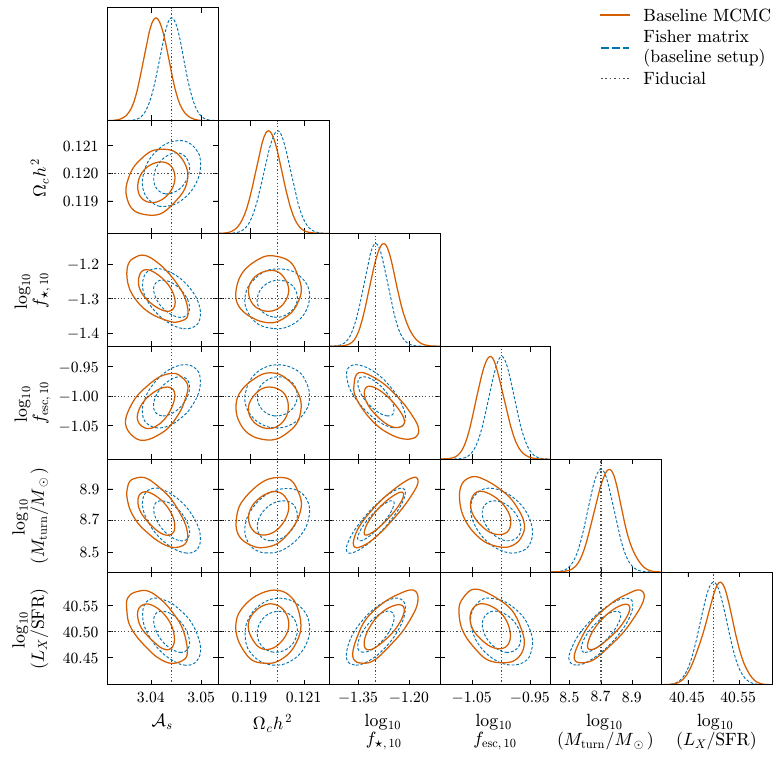}
\caption{Comparison between baseline MCMC posteriors (solid orange) and Fisher-matrix forecasts (dashed blue) for the cosmological parameters \(\mathcal{A}_s\equiv\ln(10^{10}A_s)\) and \(\Omega_c h^2\), together with the
four baseline astrophysical parameters. The vertical and horizontal lines refer to the fiducial values and the contours refer to the \(68\%\) and \(95\%\) confidence levels (CLs).}
\label{fig:fisher_mcmc}
\end{figure*}

\begin{figure*}[t]
\centering
\includegraphics[width=\textwidth]{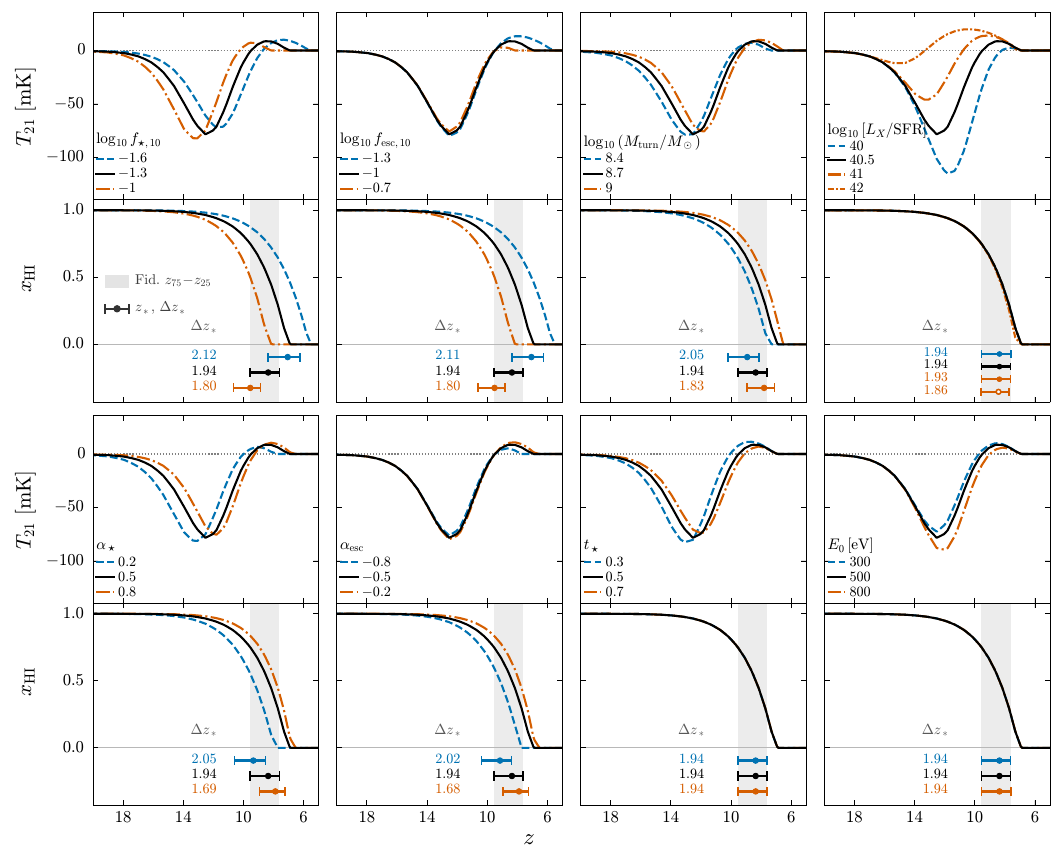}
\caption{Effects of astrophysical parameters on the 21-cm global signal \(T_{21}(z)\) and neutral hydrogen fraction \(x_{\rm HI}(z)\) with the EoR labeled by the gray bands. We vary each parameter and show its impact on $T_{21}(z)$, $x_{\rm HI}(z)$, \(\zre\) and \(\Dz\).}
\label{fig:parameter_response}
\end{figure*}

\begin{figure}[tbp]
\centering
\includegraphics[width=\columnwidth]{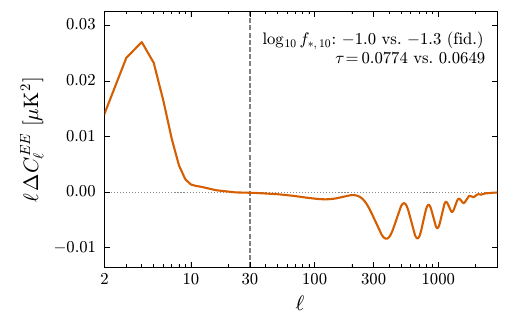}
\caption{Effects of astrophysical parameters on the CMB $EE$ power spectrum. The main effect is the reionization bump at large scales and the \(e^{-2\tau}\) suppression at small scales. The CMB power spectra are mainly sensitive to the optical depth so the CMB cannot break the degeneracies among the astrophysical parameters.}
\label{fig:cmb_ee_response}
\end{figure}

To avoid the strong degeneracies among these astrophysical parameters~\cite{Park2019_21cmFASTGalaxyParameters,Mason2023_21cmfish}, we choose a four-parameter set \(f_{\star,10}\), \(f_{{\rm esc},10}\), \(M_{\rm turn}\), and \(L_X/{\rm SFR}\) for the baseline analysis, but we also vary the other astrophysical parameters to investigate their impact on both the global signal and ionization history.

We assume a global signal configuration similar to the Radio Experiment for the Analysis of Cosmic Hydrogen (REACH)~\cite{deLeraAcedo2022_REACH,Saxena2024_REACHSBI} covering the frequency range of 50--\(200~{\rm MHz}\) (\(6.10\lesssim z\lesssim 27.41\)) in 151 bands with a spectral resolution of \(1~{\rm MHz}\). The mock global signal measured at the $i$-th band is described as
\begin{equation}
d_i^{\hi} = T_{\rm fg}^{\rm mock}(\nu_i)+T_{21}(\nu_i) + n_i^{\rm th}+\Delta d_i^{\rm sys},
\label{eq:t21_mock}
\end{equation}
where \(T_{\rm fg}^{\rm mock}\) refers to the sky-averaged foreground contamination which is simulated by the \texttt{PyGDSM} package~\cite{pygdsm,GSM2008}, \(n_i^{\rm th}\) is instrumental thermal noise, and $\Delta d_i^{\rm sys}$ denotes a component due to the systematic effects.

Although the Galactic synchrotron emission is about four orders of magnitude brighter than the 21-cm signal as seen from Fig.~\ref{fig:foreground_residuals}, it can be fitted by a polynomial model
\begin{equation}
\ln T_{\rm fg}(\nu;\bm{a}) =
\sum_{k=0}^{n_{\rm fg}} a_k \left[\ln\left(\frac{\nu}{\nu_0}\right)\right]^k,
\label{eq:foreground_model}
\end{equation}
by assuming that the foreground has a smooth spectral energy distribution (SED)~\cite{PritchardLoeb2012_21cmReview,Harker2016_GlobalSignalParametrizations,Anstey2021_GlobalForegroundBayesian}.
Here, $\nu_0=125~{\rm MHz}$, and parameters \(\bm a\) are the amplitudes fitted from the mock data.

The polynomial order \(n_{\rm fg}\) should be optimized with detailed investigations since a low-order polynomial fitting cannot effectively suppress the residuals while a high-order polynomial fitting may cause a signal loss. As shown in Fig.~\ref{fig:foreground_residuals}, a fourth-order polynomial at \(n_{\rm fg}=4\) can fit the mock foreground with a satisfactory residual level below the noise, so we adopt it as the baseline. To check the impact of different polynomial orders, we also test \(n_{\rm fg}=6\) and \(n_{\rm fg}=8\).

We model the thermal noise of the instrument with the radiometer equation
\begin{equation}
\sigma_i^{\rm th} =\frac{T_{\rm sky}(\nu_i)+T_{\rm rec}}{\sqrt{t_{\rm int}\Delta\nu}},
\label{eq:radiometer_noise}
\end{equation}
where the integration time is \(t_{\rm int}=100~{\rm h}\), receiver temperature is \(T_{\rm rec}=600~{\rm K}\), and spectral resolution is \(\Delta\nu=1~{\rm MHz}\)~\cite{deLeraAcedo2022_REACH}.

To account for the systematic effects such as imperfect beam-chromaticity corrections, calibration or bandpass errors, and foreground mismatch, we draw a Gaussian random $\Delta d^{\rm sys}$ at each band, assuming that the neighboring bands are correlated with a length $L_{\rm res}$ and the variance of the systematic component for a single band is $A_{\rm res}^2$. The systematic component is thus sampled from the covariance in the frequency domain as~\cite{Mertens2018_GPR,Heimersheim2024_FlexKnotGP}
\begin{equation}
K_{ij}^{\rm res} =
A_{\rm res}^2
\exp\left[-\frac{(\nu_i-\nu_j)^2}{2L_{\rm res}^2}\right].
\label{eq:residual_covariance}
\end{equation}
In the fiducial model, we set \(A_{\rm res}=0\) and \(L_{\rm res}=2~{\rm MHz}\) but we also test nonzero systematic effects with \(A_{\rm res}=1\) and \(2~{\rm mK}\).

Given the fact that the noise and the residual are independent Gaussian fields, we can marginalize the systematic components assuming that they are not correlated with other components of the global signal; thus, the covariance of the foreground-removed data is
\begin{equation}
\bm{C}^{\hi}=\operatorname{diag}\!\left[(\sigma_i^{\rm th})^2\right]+\bm{K}^{\rm res}.
\label{eq:t21_covariance}
\end{equation}

Thus, the global signal model with cosmological and astrophysical parameters $\bm\theta$ and foreground parameters $\bm{a}$ can be expressed as
\(m_i^{\hi}(\bm{\theta},\bm{a})=T_{21}(\nu_i;\bm{\theta})+T_{\rm fg}(\nu_i;\bm{a})\),
with a log-likelihood function defined as
\begin{equation}
-2\ln\mathcal{L}_{\hi}
=
\left(\bm{d}^{\hi}-\bm{m}^{\hi}\right)^T
\left(\bm{C}^{\hi}\right)^{-1}
\left(\bm{d}^{\hi}-\bm{m}^{\hi}\right).
\label{eq:t21_likelihood}
\end{equation}

\section{Impact of ionization history on the cosmic microwave background}
\label{sec:cmb}
We feed the Boltzmann code \camb\ with the same volume-averaged ionization history
\begin{equation}
x_e(z)=(1+f_{\rm He})[1-x_{\rm HI}(z)]
\end{equation}
derived from \hifast. We assume a Helium fraction $f_{\rm He} \equiv n_{\rm He}/n_{\rm H} \simeq 0.08$ and a \({\rm He\,II}\) reionization around \(z\simeq 3.5\) which is incorporated by the default \camb\ routines~\cite{Lewis2008_Reionization}. We then use \camb\ to calculate the lensed \(TT\), \(TE\), and \(EE\) power spectra.

We generate two mock datasets at large ($2\leq\ell\leq 50$) and small ($51\leq\ell\leq3000$) angular scales following configurations of LiteBIRD-like and CMB-S4-like experiments, respectively~\cite{Brinckmann2019_NeutrinoMass,Modak2023_LiteBIRDCMBS4}. Finally, we combine both datasets and generate the CMB mock data in the full range $2\leq\ell\leq 3000$ with experimental specifications listed in Table~\ref{tab:cmb_mock_settings}.

We use the beam-deconvolved noise spectra as
\begin{equation}
N_\ell^{X} =
\Delta^2_X
\exp\left[\frac{\ell(\ell+1)\theta_{\rm FWHM}^2}{8\ln2}\right].
\label{eq:cmb_instrument_noise}
\end{equation}
Here, \(X\in\{TT,EE\}\), \(\Delta_X\) is the noise level and \(\theta_{\rm FWHM}\) is the beam size.

Also, we adopt Planck-calibrated power-law templates, instead of performing a map-level foreground removal, for modeling the Galactic dust foreground~\cite{Planck2020_CMBLikelihood,Planck2020_PolarizedDust} and the foreground power spectra are described as
\begin{equation}
D_\ell^{XY,{\rm dust}}=A^{XY,{\rm dust}}
\left(\frac{\ell}{\ell_0}\right)^{\alpha_{XY}+2},
\label{eq:cmb_tt_dust_angular_template}
\end{equation}
where \(D_\ell=\ell(\ell+1)C_\ell/2\pi\) and the pivotal multipole is $\ell_0=80$. We assume a foreground-removal efficiency of \(\epsilon_d=0.01\) and estimate the foreground residuals as \(C_{\ell}^{XY,{\rm res}}=\epsilon_d\,C_{\ell}^{XY,{\rm dust}}\). For modeling the dust foreground residuals, we choose the fiducial parameters as \(A^{EE}=0.52~\mu{\rm K}^2\) and \(\alpha_{EE}=-2.42\) for low-\(\ell\), and \(A^{EE}=0.17~\mu{\rm K}^2\) (\(\alpha_{EE}=-2.28\)), \(A^{TE}=0.48~\mu{\rm K}^2\) (\(\alpha_{TE}=-2.50\)), and \(A^{TT}=8.44~\mu{\rm K}^2\) (\(\alpha_{TT}=-2.57\)) for high-\(\ell\). We show the power spectra in Fig.~\ref{fig:cmb_mock} for the CMB and Galactic dust residuals while neglecting the Galactic synchrotron residuals.

We construct $TT$, $TE$, and $EE$ power spectra with the model
\begin{equation}
\widetilde C_\ell^{XY}=A^{XY,{\rm res}}C_\ell^{XY,{\rm res}}+C_\ell^{XY,{\rm CMB}}+N_{\ell}^{XY},
\label{eq:cmb_highell_model}
\end{equation}
and split the full multipole range $2\leq\ell\leq 3000$ into the low-$\ell$ and high-$\ell$ regimes to account for different power spectrum distributions.

\begin{table}[t]
\centering
\caption{Experimental specifications for the CMB mock data.}
\label{tab:cmb_mock_settings}
\small
\begin{tabular}{@{}lcc@{}}
\toprule
 & LiteBIRD-like & CMB-S4-like \\
\midrule
Spectra & \(EE\) & \(TT\), \(TE\), \(EE\) \\
Multipoles & \(2\)--\(50\) & \(51\)--\(3000\) \\
\(f_{\rm sky}\) & \(0.7\) & \(0.4\) \\
Beam FWHM & \(31'\) & \(3'\) \\
\(\Delta_{TT}\) [\(\mu{\rm K\,arcmin}\)] & --- & \(1.0\) \\
\(\Delta_{EE}\) [\(\mu{\rm K\,arcmin}\)] & \(5.8\) & \(1.41\) \\
\bottomrule
\end{tabular}
\end{table}

We only consider low-$\ell$ $EE$ power spectra which satisfy the Wishart distribution~\cite{wishart}
\begin{equation}
-2\ln\mathcal{L}_{\rm lowE}
=
\sum_{\ell=2}^{50}
\nu_\ell
\left[
\frac{\widehat C_\ell^{EE}}{\widetilde C_\ell^{EE}}
-\ln\left(\frac{\widehat C_\ell^{EE}}{\widetilde C_\ell^{EE}}\right)
-1
\right],
\label{eq:cmb_lowe_likelihood}
\end{equation}
and omit the large-scale $TT$ and $TE$ power spectra to avoid potential foreground contamination and systematic issues. Here, \(\widehat C_\ell^{EE}\) is the mock power spectrum and \(\nu_\ell=(2\ell+1)f_{\rm sky}\) denotes the number of effective modes.

For the high-$\ell$ multipoles, we assume the power spectra are Gaussian
distributed, and the covariance of the power spectra at a single multipole is~\cite{Knox1995_CMBForecast,wishart}
\begin{equation}
\Sigma\!\left(C_\ell^{XY},C_\ell^{WZ}\right)
=
\frac{\widetilde C_\ell^{XW}\widetilde C_\ell^{YZ}
+\widetilde C_\ell^{XZ}\widetilde C_\ell^{YW}}
{(2\ell+1)f_{\rm sky}}.
\label{eq:cmb_covariance}
\end{equation}
We then bin the high-$\ell$ power spectra as
\begin{equation}
C_b^{XY}=\sum_{\ell\in b}w_\ell\,C_\ell^{XY},
\qquad
w_\ell=\frac{2\ell+1}{\sum_{\ell'\in b}(2\ell'+1)},
\label{eq:cmb_binning}
\end{equation}
and the binned covariance is
\begin{equation}
\Sigma_b\!\left(C_b^{XY},C_b^{WZ}\right)
=
\frac{\left\langle\widetilde C_\ell^{XW}\widetilde C_\ell^{YZ}
+\widetilde C_\ell^{XZ}\widetilde C_\ell^{YW}\right\rangle_b}
{(2\ell_b+1)f_{\rm sky}\Delta\ell},
\label{eq:cmb_binned_covariance}
\end{equation}
where $\langle \cdot\rangle_b\equiv\sum_{\ell\in b}w_\ell \cdot$ is the
weighted average over bin $b$, $\ell_b$ is the central multipole of
the bin, and $\Delta\ell$ is the width of the bin.

The likelihood function can then be expressed as
\begin{equation}
\ln\mathcal{L}_{\rm high}
=
-\frac{1}{2}
\sum_b
(\bm{d}_b-\bm{\mu}_b)^T
\bm{\Sigma}_b^{-1}
(\bm{d}_b-\bm{\mu}_b)
+{\rm const.},
\label{eq:cmb_likelihood}
\end{equation}
where \(\bm{d}_b\) and \(\bm{\mu}_b\) denote the bandpower vectors of \((TT, TE, EE)\) in multipole bin \(b\), with the
corresponding binned covariance \(\bm{\Sigma}_b\).

The joint likelihood of the mock data is thus
$\mathcal{L}_{\rm tot}=\mathcal{L}_{\rm lowE}\mathcal{L}_{\rm high}\mathcal{L}_{\rm HI}$.

\section{Bayesian analysis}
\label{sec:inference}
In this work, we adopt the Bayesian analysis framework and sample the parameter posterior distributions from
\begin{equation}
P(\bm{\theta},\bm{a}\mid\bm{d})\propto\mathcal{L}_{\rm tot}(\bm{d}\mid \bm{\theta},\bm{a})\,\pi(\bm{\theta},\bm{a})
\label{eq:posterior}
\end{equation}
by performing the Markov chain Monte Carlo (MCMC) simulations with \texttt{Cobaya}~\cite{TorradoLewis2021_Cobaya} and analyze the samples with \texttt{GetDist}~\cite{Lewis2025_GetDist}. Here, \(\pi\) denotes the priors. The cosmological parameters are
\begin{equation}
\bm{\theta}_{\rm cosmo} =
\{100\theta_s,\Omega_b h^2,\Omega_c h^2,\ln(10^{10}A_s),n_s\},
\end{equation}
with fiducial values as the Planck 2018 best-fit values~\cite{Planck2020_CosmologicalParameters}. In addition, we consider one massive neutrino with \(m_\nu=0.06~{\rm eV}\)~\cite{Planck2020_CosmologicalParameters} and \(N_{\rm eff}=3.044\)~\cite{Bennett2021_Neff}. The astrophysical parameters in the baseline setting are
\begin{equation}
\begin{aligned}
\bm{\theta}_{\rm astro} = \{&\log_{10}f_{\star,10},\ \log_{10}f_{{\rm esc},10},\\
&\log_{10}(M_{\rm turn}/M_\odot),\ \log_{10}[L_X/{\rm SFR}]\},
\end{aligned}
\end{equation}
with the flat priors listed in Table~\ref{tab:astro_params}. We construct a six-parameter model by adding the mass slopes \(\alpha_\star\) and \(\alpha_{\rm esc}\) and an eight-parameter model by adding \(t_\star\) and \(E_0\). Note that the optical depth \(\tau\) is a derived parameter and cannot vary as a free parameter in this work. We also vary other foreground parameters including CMB dust amplitudes \(A^{XY,{\rm dust}}\) and the \(n_{\rm fg}+1\) polynomial coefficients \(a_k\) for modeling the foreground residuals of the global signal as described in Eq.~\eqref{eq:foreground_model}.

We also adopt the Fisher matrix formalism
\begin{equation}
F_{ij}
=
\left.\frac{\partial\bm{\mu}^T}{\partial\theta_i}\right|_{\rm fid}
\bm{\Sigma}_{\rm fid}^{-1}
\left.\frac{\partial\bm{\mu}}{\partial\theta_j}\right|_{\rm fid},
\label{eq:fisher_basic}
\end{equation}
to cross-check the posterior distributions for the parameters~\cite{Tegmark1997_KL,Mason2023_21cmfish}. Here, \(\bm{\mu}\) is a data vector of the model and \(\bm{\Sigma}_{\rm fid}\) is the covariance matrix determined with the fiducial values. In Fig.~\ref{fig:fisher_mcmc}, we validate that the posterior distributions derived from the Fisher matrix formalism are consistent with those of the MCMC simulations.

We summarize different tests in Table~\ref{tab:case_suite}. For the baseline analysis, we combine the mock datasets of both the CMB and the global signal, for which the mock foreground is simulated with \texttt{PyGDSM} and fitted with a fourth-order polynomial (\(n_{\rm fg}=4\)), and the systematic component is not considered.
We also vary systematics models with different amplitudes at \(A_{\rm res}=1\) and \(2~{\rm mK}\) and investigate the impact of different astrophysical effects on the parameter posterior distributions with \(n_{\rm astro}=4\), 6, and 8 astrophysical parameters.
\begin{table}[t]
\centering
\caption{A summary of different tests performed in this work.}
\label{tab:case_suite}
\small
\begin{tabular}{@{}lcccc@{}}
\toprule
Case & \(n_{\rm astro}\) & \(n_{\rm fg}\) &
\(A_{\rm res}\,[{\rm mK}]\) & Figures \\
\midrule
CMB only & 4 & --- & --- & Fig.~\ref{fig:baseline_posteriors}\\
CMB+21 cm & 4 & 4 & 0 & Fig.~\ref{fig:baseline_posteriors}\\
\(\ares=1~{\rm mK}\) & 4 & 4 & 1 & Fig.~\ref{fig:systematic_amplitude}\\
\(\ares=2~{\rm mK}\) & 4 & 4 & 2 & Fig.~\ref{fig:systematic_amplitude}\\
\(\nfg=6\) & 4 & 6 & 0 & Fig.~\ref{fig:foreground_order}\\
\(\nfg=8\) & 4 & 8 & 0 & Fig.~\ref{fig:foreground_order}\\
\(n_{\rm astro}=6\) & 6 & 4 & 0 & Fig.~\ref{fig:extended_astrophysics}\\
\(n_{\rm astro}=8\) & 8 & 4 & 0 & Fig.~\ref{fig:extended_astrophysics}\\
\bottomrule
\end{tabular}
\end{table}

\begin{figure*}[!htbp]
\centering
\includegraphics[width=\textwidth]{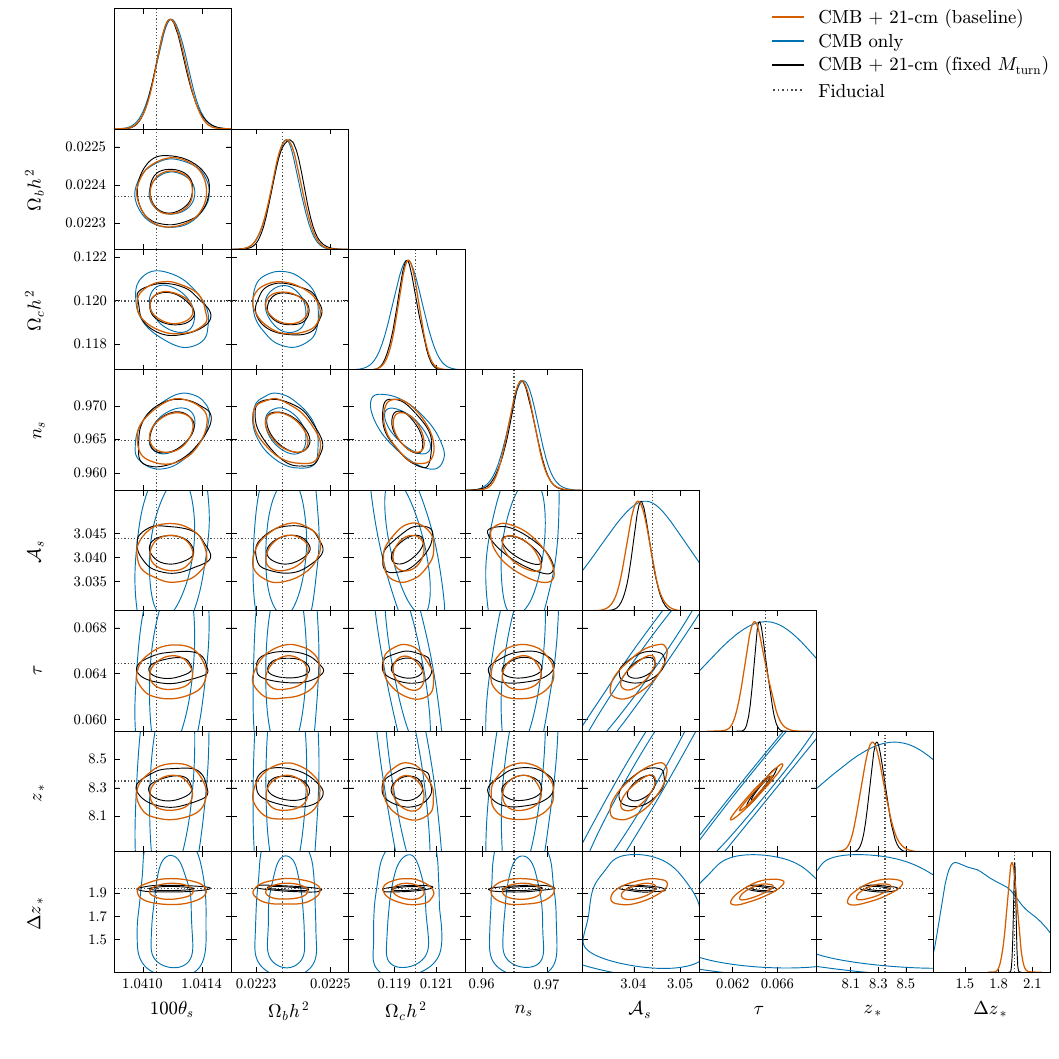}
\caption{Joint posterior distributions of five cosmological parameters (\(100\theta_s\), \(\Omega_b h^2\), \(\Omega_c h^2\), \(n_s\), and \(\mathcal{A}_s\equiv\ln(10^{10}A_s)\)) and the three reionization parameters (\(\tau\), \(\zre\), and \(\Dz\)) for the baseline (orange), CMB only (blue), and the baseline with \(M_{\rm turn}\) fixed at its fiducial value (black). The contours refer to the \(68\%\) and \(95\%\) CLs and the dotted lines refer to the fiducial values.}
\label{fig:baseline_posteriors}
\end{figure*}

\section{Results and discussions}
\label{sec:results}

The CMB power spectra can set stringent limits on the physics of the early universe, whereas the global signal can trace the ionization history in the late universe. In particular, we have investigated the detailed impact of different astrophysical parameters on both the global signal and CMB power spectra in Figs.~\ref{fig:parameter_response} and \ref{fig:cmb_ee_response}. To check the constraints quantitatively, we sample the posterior distributions of both the cosmological and astrophysical parameters using MCMC simulations.

As seen from Fig.~\ref{fig:parameter_response}, a higher star-formation efficiency \(f_{\star,10}\) or a smaller halo mass $M_{\rm turn}$ can lead to an earlier formation of the first objects which subsequently results in an earlier absorption trough and reionization. Therefore, the two parameters are degenerate in such a way that a higher star-formation efficiency is correlated with a larger turnover halo mass.
The escape fraction \(f_{{\rm esc},10}\) mainly affects the ionization process at the end of the EoR when the neutral hydrogen enters the emission phase so the absorption trough remains unchanged but the EoR would end earlier with large escape fractions.
The three parameters $f_{\star, 10}$, $f_{\rm esc, 10}$ and $M_{\rm turn}$ have a similar impact on the EoR timing. In particular, a larger turnover mass can delay the EoR similar to a smaller star-formation efficiency or a smaller escape fraction. However, the former can lead to a rapid reionization given the much rarer distribution of more massive halos whereas the latter can yield a slow reionization process.
The X-ray luminosity per unit star-formation rate \(L_X/{\rm SFR}\) barely changes the ionization history since it mainly regulates the heating process since the beginning of EoR. With higher X-ray luminosity, neutral hydrogen can be heated and transformed from absorption to emission more quickly.

We also show how the global signal, ionization history, the EoR timing and its duration can be affected by other astrophysical parameters including the spectral indices $\alpha_\star$, $\alpha_{\rm esc}$, a characteristic timescale $t_\star$ and a cutoff energy scale of the X-ray luminosity at the bottom of Fig.~\ref{fig:parameter_response}.

In Fig.~\ref{fig:cmb_ee_response}, we show the impact of the astrophysical parameters on the CMB power spectra. The Thomson scattering of small-scale CMB fluctuations, which are affected by the modified electron density of altered ionization history, can suppress the CMB \(TT\) and \(EE\) spectra by a factor of \(e^{-2\tau}\). On large angular scales, the Thomson scattering of the electrons and the CMB temperature quadrupole $\Theta_2$ can generate $E$-mode polarization which is proportional to $\dot\tau \Theta_2$. Thus, the amplitude of large-scale $E$-mode power spectra is proportional to $\tau^2$, exhibiting a reionization bump at $\ell<10$. The CMB power spectra can constrain the optical depth which only contains the information of the integrated electron density along the line of sight, and cannot distinguish those individual astrophysical effects illustrated in Fig.~\ref{fig:parameter_response}. For example, the effects of parameters
\(f_{\star,10}\) and \(f_{{\rm esc},10}\) on the CMB power spectra are nearly identical. Thus, we can combine the global signal with the CMB power spectra to break the parameter degeneracies.

In Fig.~\ref{fig:baseline_posteriors}, we compare the constraints of the cosmological parameters using CMB alone with those from the joint datasets. We find that the CMB alone can set stringent constraints on the cosmological parameter set \(100\theta_s\), \(\Omega_bh^2\), \(\Omega_ch^2\), \(n_s\) and the global signal can only mildly improve the constraints. In contrast, the CMB power spectra, which are almost unaffected by astrophysical effects, can serve as priors on the cosmological parameters, thereby enhancing the constraints obtained from the global signals. In this work, we refer to the ``Baseline dataset'' as the combination of both the CMB and the global signal without systematic effects.

We show the constraints of the EoR parameters in Fig.~\ref{fig:baseline_posteriors} and summarize the marginalized \(68\%\) constraints for all cases in Table~\ref{tab:eor_constraints}. The statistical uncertainty of \(\tau\) from the baseline dataset (\(\sigma(\tau)=0.0010\), compared with \(0.0054\) for CMB alone) is only half of that achieved from the cosmic-variance-limited (CVL) CMB datasets~\cite{Calabrese2017_PIXIE}, demonstrating that the global signal has promising constraining power on the astrophysical effects.

\begin{figure}[!htbp]
\centering
\includegraphics[width=0.8\columnwidth]{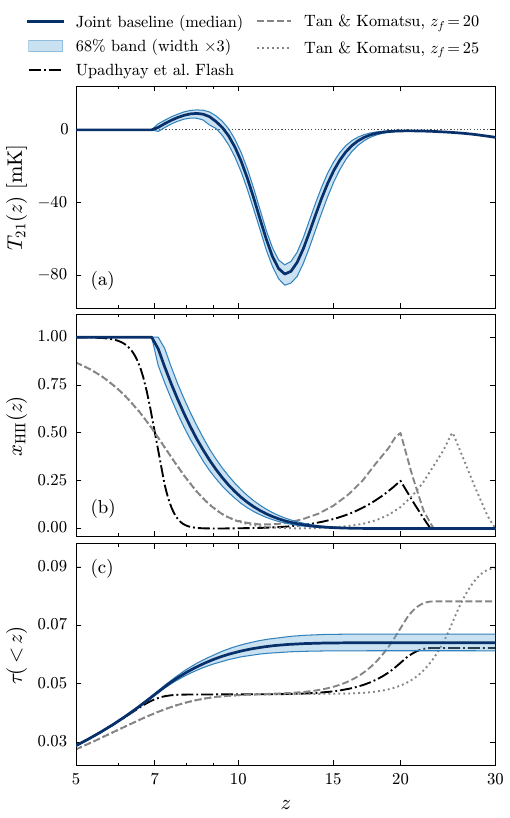}
\caption{Reconstructed global signal \(T_{21}(z)\), ionized fraction \(x_{\rm HII}(z)\), and cumulative optical depth \(\tau(<z)\) over \(z\in[5,30]\) from the baseline MCMC samples. We show the posterior median in a solid line and the 1-$\sigma$ band in a shaded region with the width multiplied by a factor of three for visualization purposes. We also show other exotic ionization histories from the flash and Population III.1 flash models (with flash redshifts \(z_f=20\) and 25) in the middle and bottom panels as a comparison~\cite{Upadhyay2026_FlashReionization,Tan2026_PopIIIFlash}.}
\label{fig:reconstructed_history}
\end{figure}

\begin{table}[t]
\centering
\caption{Fiducial values and marginalized posterior medians with \(68\%\) credible intervals on \(\tau\), \(\zre\), and \(\Dz\) for all cases listed in Table~\ref{tab:case_suite}.}
\label{tab:eor_constraints}
\small
\renewcommand{\arraystretch}{1.22}
\begin{tabular}{@{}lccc@{}}
\toprule
Case & \(\tau\) & \(\zre\) & \(\Dz\) \\
\midrule
Fiducial & \(0.0649\) & \(8.35\) & \(1.94\) \\
\midrule
CMB only & \(0.0648^{+0.0054}_{-0.0054}\) & \(8.38^{+0.51}_{-0.53}\) & \(1.69^{+0.38}_{-0.30}\) \\
CMB+21 cm & \(0.0640^{+0.0010}_{-0.0009}\) & \(8.26^{+0.08}_{-0.08}\) & \(1.92^{+0.05}_{-0.05}\) \\
\(\ares=1~{\rm mK}\) & \(0.0639^{+0.0015}_{-0.0013}\) & \(8.25^{+0.13}_{-0.12}\) & \(1.92^{+0.06}_{-0.06}\) \\
\(\ares=2~{\rm mK}\) & \(0.0642^{+0.0035}_{-0.0023}\) & \(8.27^{+0.31}_{-0.21}\) & \(1.93^{+0.09}_{-0.09}\) \\
\(\nfg=6\) & \(0.0636^{+0.0011}_{-0.0010}\) & \(8.24^{+0.09}_{-0.08}\) & \(1.88^{+0.09}_{-0.07}\) \\
\(\nfg=8\) & \(0.0633^{+0.0015}_{-0.0012}\) & \(8.21^{+0.10}_{-0.09}\) & \(1.83^{+0.18}_{-0.13}\) \\
\(n_{\rm astro}=6\) & \(0.0628^{+0.0025}_{-0.0021}\) & \(8.16^{+0.20}_{-0.16}\) & \(1.79^{+0.25}_{-0.20}\) \\
\(n_{\rm astro}=8\) & \(0.0622^{+0.0020}_{-0.0020}\) & \(8.11^{+0.16}_{-0.16}\) & \(1.73^{+0.20}_{-0.22}\) \\
\bottomrule
\end{tabular}
\end{table}

In addition, we find that the turnover halo mass can nontrivially change the degeneracy directions between the EoR timing and duration. As investigated in Fig.~\ref{fig:baseline_posteriors}, increasing the turnover halo mass can introduce correlations between the EoR timing and duration while fixing the mass would eliminate such a correlation and restore the anti-correlation imposed by other parameters such as the star-formation efficiency and escape fractions.

In Fig.~\ref{fig:reconstructed_history}, we show the reconstructed ionization history and optical depth from
the baseline MCMC samples, with bands denoting the 68\% credible intervals under
the \texttt{21cmFAST} parametrization. Compared with the CMB-only constraints in
Table~\ref{tab:eor_constraints}, the combination of CMB and the global signal can effectively tighten constraints on the reionization history, reducing \(\sigma(\zre)\) from 0.52 to 0.08 and \(\sigma(\Dz)\) from 0.34 to 0.05. We
also overlay the early ionization by metal-free primordial stars~\cite{Tan2026_PopIIIFlash} and the
``Flash'' ionization~\cite{Upadhyay2026_FlashReionization} for illustration, representing non-standard reionization histories; a quantitative test of such non-monotonic histories is left for future work.

By combining the CMB with the global signal, the improved sensitivity of the \(\tau\) measurement will be crucial for determining the sum of neutrino masses and neutrino mass hierarchy since there is a strong correlation between these two parameters~\cite{Liu2016_TauNuisance,Calabrese2017_PIXIE}.

The baseline setting does not account for the impact of foreground residuals, systematic effects and other astrophysical effects. We extend the analysis to examine each of these effects in the following.

\begin{figure}
\centering
\includegraphics[width=8.18cm]{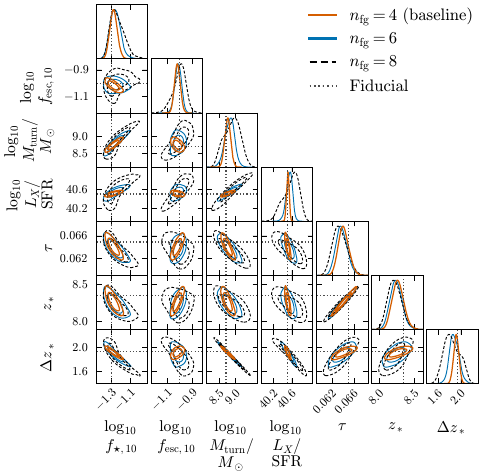}
\caption{Joint posterior distributions for foreground models with extended polynomial orders at \(n_{\rm fg}=4\), 6, and 8. Other descriptions are the same as Fig.~\ref{fig:baseline_posteriors}.}
\label{fig:foreground_order}
\end{figure}

The foreground model in Eq.~(\ref{eq:foreground_model}) can be expanded up to higher orders which can presumably achieve a significant foreground removal. However, reducing the foreground residuals can incur extra statistical uncertainties as a tradeoff~\cite{Liu2013_DesignersGuide,Heimersheim2024_FlexKnotGP}. By increasing \(n_{\rm fg}\) from four to eight in Fig.~\ref{fig:foreground_order}, the foreground can start mimicking the absorption trough, making it less sensitive to constrain the X-ray heating process and the EoR duration. Therefore, the statistical uncertainties of the astrophysical parameters \(L_X\) and \(\Dz\) can be increased by factors of a few, whereas the errors of \(\tau\) and \(\zre\) are only slightly affected.

\begin{figure}
\centering
\includegraphics[width=\columnwidth]{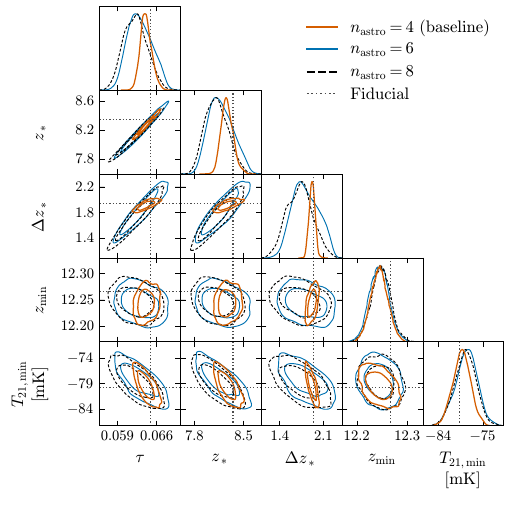}
\caption{Correlations of astrophysical effects between the EoR and the absorption trough. We derive the timing \(z_{\min}\) and the amplitude \(T_{21,\min}\) of the absorption trough for the models with \(n_{\rm astro}=4\), 6, and 8. The description is the same as Fig.~\ref{fig:baseline_posteriors}.}
\label{fig:absorption_trough}
\end{figure}

The inferred EoR properties are also correlated with the amplitude of the absorption trough because both epochs experienced similar astrophysical effects as the baryon temperature increased. We show the derived parameters describing both the timing and amplitude of the absorption trough in Fig.~\ref{fig:absorption_trough}.

The \texttt{PyGDSM} mock foreground is smooth and can be fitted by \(n_{\rm fg}=4\) with residuals well below the thermal noise. The higher-order coefficients are consistent with zero if they are allowed to vary, although they still enlarge the uncertainties. However, the choice of the polynomial order for the observational datasets should be optimized to simultaneously achieve minimal foreground residuals and statistical uncertainties for given experiment settings~\cite{Bernardi2016_GlobalSignalBayesian,Harker2016_GlobalSignalParametrizations}. In addition, other issues such as instrumental calibration and beam chromaticity would further challenge the polynomial subtraction of the foreground. The discussions of these effects are beyond the scope of this work and we would like to defer these discussions to future work.

\begin{figure}
\centering
\includegraphics[width=8.18cm]{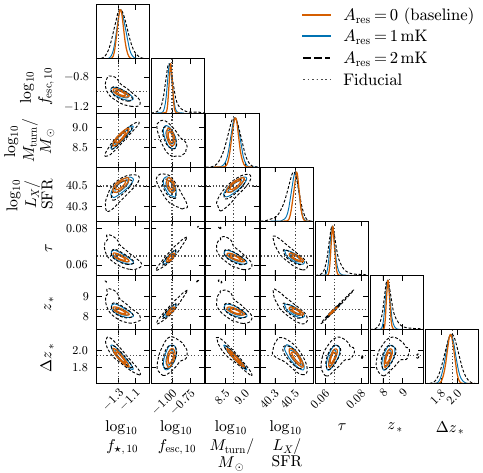}
\caption{Joint posterior distributions for different systematic amplitudes at
\(A_{\rm res}=0\), 1, and \(2~{\rm mK}\). The other descriptions are the same as Fig.~\ref{fig:baseline_posteriors}.}
\label{fig:systematic_amplitude}
\end{figure}

\begin{figure*}[t]
\centering
\includegraphics[width=0.9\textwidth]{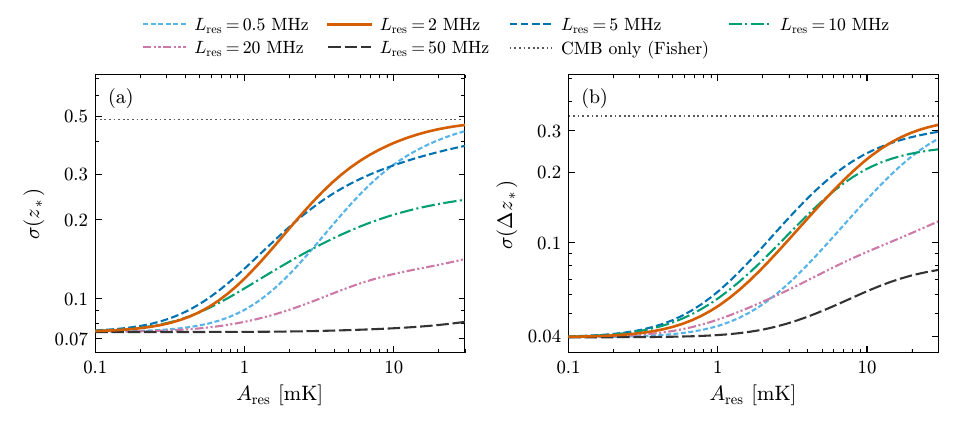}
\caption{Fisher-matrix predicted uncertainties for the EoR timing \(\sigma(\zre)\) (a) and duration \(\sigma(\Dz)\) (b) as functions of the systematic amplitude \(A_{\rm res}\) and correlation length \(L_{\rm res}\). The horizontal dotted lines denote the uncertainties estimated from CMB alone.}
\label{fig:residual_coherence}
\end{figure*}
\begin{figure*}[t]
\centering
\includegraphics[width=\textwidth]{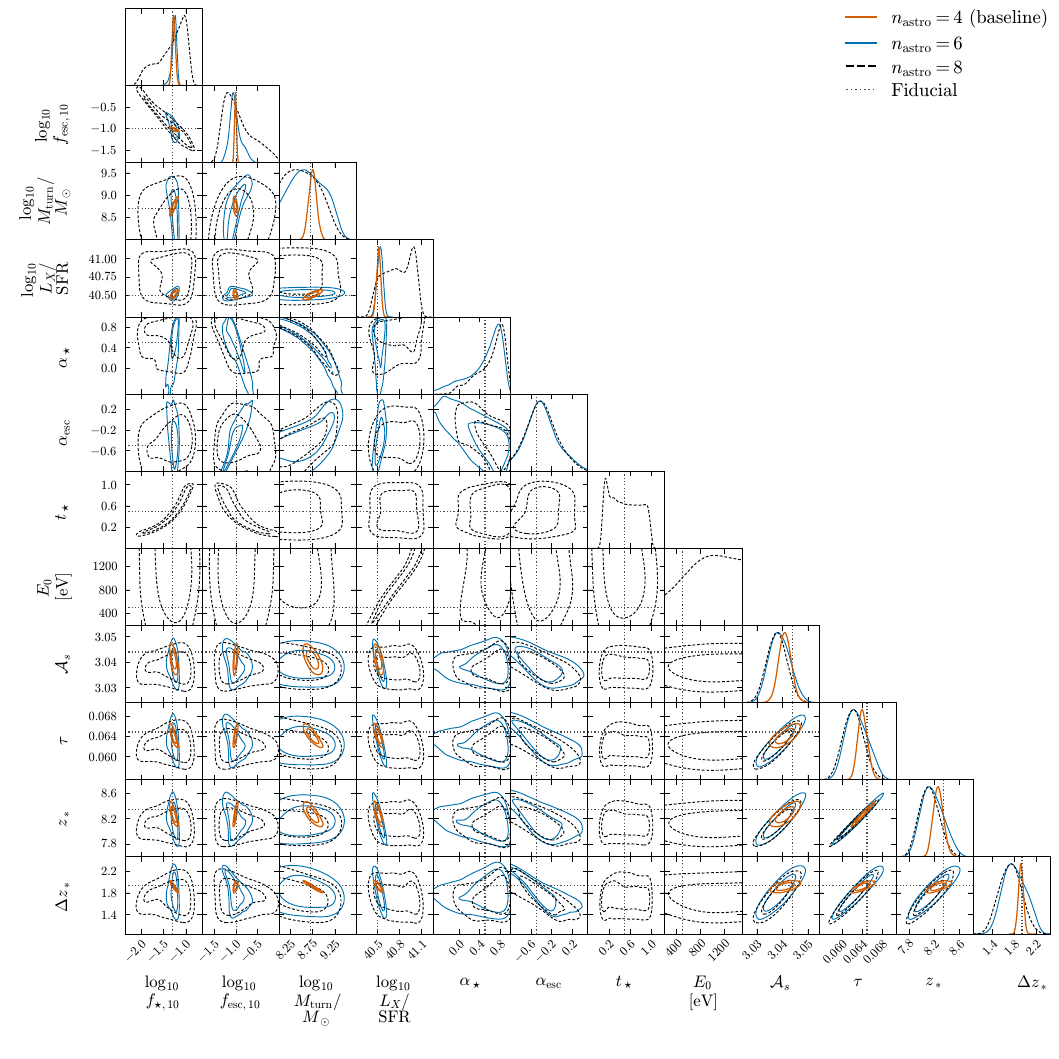}
\caption{Joint posterior distributions for extended astrophysical effects with \(n_{\rm astro}=4\), 6, and 8. Other descriptions are the same as Fig.~\ref{fig:baseline_posteriors}.}
\label{fig:extended_astrophysics}
\end{figure*}

To check the systematic issues, we model a frequency-dependent monopole signal by  assuming it is a random variable drawn from a multivariate Gaussian distribution as described in Eq.~(\ref{eq:residual_covariance}), where $A_{\rm res}$ and $L_{\rm res}$ refer to the amplitude of the monopole and correlation length in the frequency domain. We generate the mock data with different amplitudes $A_{\rm res}$ while keeping the correlation length $L_{\rm res}$ fixed at 2 MHz. As seen from Fig.~\ref{fig:systematic_amplitude}, the posterior distributions of the astrophysical parameters are unbiased by the monopole signal arising from the systematic effects. One noticeable feature is that the systematic effects can significantly compromise the constraining power of the baseline datasets, e.g., \(\sigma(\zre)\) increases from 0.08 to 0.26 at \(\ares=2~{\rm mK}\). This implies that the mitigation of systematic effects should be carefully investigated for the global signal experiments.
To check further, we adopt the Fisher matrix formalism and estimate the parameter errors at arbitrary amplitudes and correlation lengths.
Figure~\ref{fig:residual_coherence} shows that the EoR timing \(\zre\) is slightly less degraded by the systematic effects than the EoR duration \(\Dz\), with both approaching their CMB-only limits for \(L_{\rm res}\approx 2\text{--}5~{\rm MHz}\) at large \(A_{\rm res}\).

So far we have focused on the global signal model with four astrophysical parameters. Next, we extend the model with a six-parameter set including two extra astrophysical parameters \(\alpha_\star\) and \(\alpha_{\rm esc}\), and an eight-parameter set including another two extra parameters \(t_\star\) and \(E_0\) in Fig.~\ref{fig:extended_astrophysics}. We have investigated detailed signatures by these extended parameters in the bottom panel of Fig.~\ref{fig:parameter_response}.

The marginalization of the parameters \(\alpha_\star\) and \(\alpha_{\rm esc}\) can significantly weaken the constraints on \(M_{\rm turn}\) and \(f_{{\rm esc},10}\) but slightly affect the constraints on \(f_{\star,10}\) and \(L_X\). For the eight-parameter model, jointly increasing \(f_{\star,10}\) and \(t_\star\) while lowering \(f_{{\rm esc},10}\) keeps both the ionizing efficiency and the star-formation rate unchanged since the ratio \(f_\star/t_\star\) is roughly fixed~\cite{Park2019_21cmFASTGalaxyParameters}.
As illustrated in Fig.~\ref{fig:parameter_response}, the delayed heating by a higher $E_0$ can be compensated by a much stronger X-ray luminosity \(L_X\). These degeneracies make the constraints on \(f_{\star,10}\), \(f_{{\rm esc},10}\), and \(L_X\) much weaker.

Despite the extra degrees of freedom, the constraints on the reionization history are less affected by both extended models: \(\sigma(\tau)\) and \(\sigma(\zre)\) are increased by a factor of two, and \(\sigma(\Dz)\) is increased from 0.05 to 0.2.

From the bottom panel of Fig.~\ref{fig:parameter_response}, we can find that increasing \(\alpha_\star\) is inclined to form stars in massive halos and delay the Lyman-$\alpha$ coupling and subsequent heating since only low-mass halos are formed during the early stages. Increasing \(\alpha_{\rm esc}\) has a similar effect to $\alpha_\star$ on the ionization history and delays the reionization with \(\zre\), \(\Dz\) and \(\tau\) decreasing.
Increasing \(t_\star\) can result in a longer star formation time and thus can delay the absorption and heating transitions but leave \(\zre\) almost unchanged.
Moreover, a larger \(E_0\) can remove the softest X-rays and delay the heating process with a deeper trough.

\section{Conclusions}
\label{sec:conclusions}

The EoR physics is vital for understanding the neutrino mass problem, the first objects as well as CMB primordial physics.
In this work, we study the constraints on the EoR physics using joint datasets combining the power spectra of next-generation CMB experiments and low-$z$ global spectra from the future radio experiments. We find that the joint dataset has promising sensitivity to probe the EoR timing and duration.

We generated mock datasets for both the CMB and global spectra with foreground, systematic effects and instrumental noise included. We performed the Bayesian analysis to infer the EoR physics and ran the MCMC simulations to sample the posterior distributions of the parameters.
As a sanity check, we adopted the Fisher matrix formalism to draw the confidence contours and compared them with those derived from MCMC samples. We found that the Fisher matrix contours are consistently overlapped with the MCMC results.

We compared the constraining power of each dataset and found the joint dataset of both the CMB and global spectrum can tightly constrain the EoR physics if foreground residuals, systematic and astrophysical effects are well understood.
By performing the polynomial fitting to the raw global spectra, we found that an optimal polynomial order is required to minimize both the foreground residuals and signal loss. Also, modeling uncertainties due to the systematic effects can greatly reduce the EoR constraints; thus, it is imperative to obtain better systematics mitigation for the future global spectrum projects. Meanwhile, it may be necessary to combine other multiwavelength astrophysical datasets in the future to reduce the astrophysical effects.
High-sensitivity spatial and temporal information from the CMB and radio experiments in the future will make unprecedented constraints on the EoR physics, potentially solving several puzzles in fundamental physics.

\begin{acknowledgments}
This work is supported by the starting grant of the University of Science and Technology of China. F.~B.~A. acknowledges the support from CAS. We acknowledge the use of public codes \hifast, \camb, \texttt{PyGDSM}, \texttt{GetDist}, and \texttt{Cobaya} for this work.
\end{acknowledgments}

\bibliography{cmb_gs_eor_arxiv}
\end{document}